\documentclass[sigconf]{acmart}

\AtBeginDocument{%
  }
\usepackage{xcolor}
\usepackage{booktabs}
\usepackage{multirow}
\usepackage{balance}
\usepackage{seqsplit}
\usepackage{placeins}
\usepackage{float}

\copyrightyear{2027}
\acmYear{2027}
\setcopyright{cc}
\setcctype{by}
\acmConference[KDD '27]{Proceedings of the 33rd ACM SIGKDD Conference on Knowledge Discovery and Data Mining V.1}{August 01--05, 2027}{San Jose, CA, USA}
\acmBooktitle{Proceedings of the 33rd ACM SIGKDD Conference on Knowledge Discovery and Data Mining V.1 (KDD '27), August 01--05, 2027, San Jose, CA, USA}
\acmDOI{10.1145/3862868.3871548}
\acmISBN{979-8-4007-3134-1/2027/08}

\usepackage{todonotes}
\presetkeys%
    {todonotes}%
    {inline,backgroundcolor=yellow}{}

\usepackage{xspace}
\usepackage{hyperref}

\begin{document}

\title{\datasetname: A Novel Dataset to Study Business-to-Business Recommendation Problems}

\author{Francesca Stefano}
\orcid{0009-0004-5992-8652}
\email{francesca.stefano@unipr.it}
\affiliation{%
  \institution{University of Parma}
  \city{Parma}
  \country{Italy}}

\author{Francesco Zanichelli}
\email{francesco.zanichelli@unipr.it}
\orcid{0000-0002-5802-8343}
\affiliation{%
  \institution{University of Parma}
  \city{Parma}
  \country{Italy}}

\author{Dietmar Jannach}
\email{dietmar.jannach@aau.at}
\orcid{0000-0002-4698-8507}
\affiliation{%
  \institution{Universität Klagenfurt}
  \city{Klagenfurt}
  \country{Austria}
}

\renewcommand{\shortauthors}{Francesca Stefano, Francesco Zanichelli, and Dietmar Jannach}
\newcommand{\datasetname}{\textsc{B2B-Parts-Rec}\xspace}
\newcommand{\faser}{\textsc{FASER}\xspace}

\begin{abstract} 
Recommender systems (RS) research is dominated almost entirely by Business-to-Consumer (\textbf{B2C}) benchmarks, such as e-commerce and media streaming, partly because of the wide availability of public datasets in these domains. The Business-to-Business (\textbf{B2B}) domain remains comparatively unexplored, largely because inter- and intra-company transactional data are highly proprietary and no comparable public datasets exist.

To support the development of RS tailored to the B2B setting, we introduce \datasetname, the first publicly available large-scale dataset of real-world B2B industrial procurement transactions, comprising 24,512 orders with 285,919 order lines collected over six years from a global network of industrial companies operating in the food and beverage manufacturing sector. After a rigorous anonymization process, we release an analysis pipeline that characterizes the domain’s distinctive statistical properties, including a strong popularity skew, marked seasonality, and a pronounced dominance of repeat purchases over item discovery. Furthermore, we provide a reproducible evaluation framework for sequential recommendation models, including a repeat-aware baseline, considering two complementary evaluation protocols.

To demonstrate that our dataset indeed contains features suitable for designing novel B2B recommendation models, we conduct experiments with a two-stage hybrid re-ranking approach, \textit{\faser} (\emph{Feature-Augmented Sequential Ranking}). \faser{} combines SASRec with LightGBM and serves as a proof of concept showing that explicitly encoding B2B-specific contextual features, such as machine compatibility and purchase recency, can lead to marked performance gains over existing sequential baselines. 

All code is publicly available at \url{https://github.com/Infraste03/B2B-Parts-Rec}, and the dataset is archived on Zenodo at \url{https://zenodo.org/records/19492687}.
\end{abstract}


\maketitle

\newcommand\kddavailabilityurl{https://doi.org/10.5281/zenodo.19492687}
\ifdefempty{\kddavailabilityurl}{}{
\begingroup\small\noindent\raggedright\textbf{Resource Availability:}\
The dataset of this paper is publicly available at \url{\kddavailabilityurl}. The source code is available at \url{https://github.com/Infraste03/B2B-Parts-Rec}.
\endgroup
}

\section{Introduction}
The availability of high-quality, domain-diverse datasets is a cornerstone of progress in recommender systems (RS) research. However, publicly available benchmarks are almost exclusively focused on B2C contexts, such as e-commerce, media streaming, and social platforms, where abundant interaction data and user preferences have enabled remarkable progress~\cite{harper2015movielens, bobadilla2013recommender}. B2B procurement, and in particular the purchase of industrial machine parts, presents a fundamentally different setting. Demand is driven by maintenance cycles and machine compatibility constraints rather than personal taste, and purchase intervals could be irregular and strongly tied to operational schedules~\cite{hinrichs2023designing, hinrichs2024user}. Despite its economic relevance, the B2B domain has received limited academic attention and cannot directly benefit from advances in B2C research~\cite {nia2019framework}. The main reason is that intra- and inter-company transactional data is highly proprietary; companies are unwilling to share it due to confidentiality concerns and competitive sensitivity, and the specific challenges of this domain remain largely unknown to the wider research community. The few existing studies on B2B RS rely on private datasets that are not publicly released~\cite{cho2023explainable}, making direct comparisons across works and reproducibility of results difficult.
A small number of publicly available datasets might appear related to the B2B setting at first glance, but do not match the scope of \datasetname. The UCI \emph{Wholesale Customers} dataset~\cite{wholesale_customers_292} reports the annual spending of 440 clients of a wholesale distributor across six product categories, but provides no timestamps, individual transactions, or item-level granularity, and is therefore unsuitable for a recommendation task. The UCI \emph{Online Retail II} dataset~\cite{online_retail_ii_502} is transactional and includes timestamps, item codes, and customer identifiers, but mixes B2C and B2B customers without a distinguishing flag, and covers a generic giftware retail domain, lacking the machine-compatibility, maintenance-cycle, and long-term operational-relationship dimensions that characterize B2B industrial procurement.
This gap in the literature reduces practical relevance and slows progress~\cite{zou2025survey}. 

To address this limitation, we introduce \datasetname, a large-scale, fully anonymized dataset of real-world B2B procurement transactions from a global network of industrial client companies operating in the food and beverage manufacturing sector. Each order in the dataset reflects a client company purchasing spare parts, machinery, or catalog-based supplies needed to operate and maintain its industrial equipment, capturing procurement behavior that is structurally different from consumer purchasing, as it is driven by operational necessity rather than individual preference. While the dataset originates from a single industrial sector, the underlying procurement dynamics, recurring maintenance-driven demand, machine compatibility constraints, and long-term client-supplier relationships are representative of B2B purchasing patterns more broadly, making \datasetname a concrete entry point for studying B2B recommendation problems. With this work, we aim to provide the research community with a concrete resource and guidance into this largely unexplored domain, laying the groundwork on which future B2B-specific recommendation models can be developed. 

Our contributions are threefold:
\begin{enumerate}
    \item we release \datasetname, comprising over 24,000 orders with more than 280,000 order lines collected in six years from a network of industrial client companies, covering thousands of unique items\footnote{Available at \url{https://github.com/Infraste03/B2B-Parts-Rec}};
    \item we provide a thorough data-analysis pipeline that quantifies the distinctive statistical properties of this domain, including purchasing patterns and temporal dynamics;
    \item we provide a reproducible benchmark of state-of-the-art recommendation models evaluated via RecBole~\cite{zhao2021recbole}, and introduce \textit{\faser}, a two-stage hybrid architecture leveraging B2B-specific features that outperforms a number of well-tuned sequential baselines\footnote{We also benchmarked several non-sequential models (BPR, ItemKNN, EASEr, LightGCN, and KGAT), but none of them proved competitive with the sequential baseline. This suggests that \datasetname{} specifically supports the development of models that explicitly account for sequential purchase patterns.}.
\end{enumerate} 
The result obtained with \textit{\faser} demonstrates that explicitly incorporating domain-specific signals reflecting the operational characteristics of B2B procurement can improve recommendation performance. Future modeling efforts in this domain should therefore build on such signals. In this context, \textit{\faser} mainly serves as a proof-of-concept that \datasetname{} contains informative domain-specific features that can be effectively leveraged to improve recommendations.

The remainder of the paper is organized as follows. Section~\ref{sec:datasetover} describes the construction and the anonymization of \datasetname and characterizes its statistical properties along popularity, temporal, and repeat-purchase dimensions. Section~\ref{sec:experiments} details the experimental setup, the benchmarked sequential models, and \textit{\faser}, the proposed two-stage hybrid architecture. Section~\ref{sec:results} reports and discusses the benchmark results, including an ablation analysis of \textit{\faser}. Section~\ref{sec:limitations} presents the main limitations of this work, and Section~\ref{sec:conclusion} concludes and outlines directions for future work.

\section{Dataset Overview}
\label{sec:datasetover}
In this section, we describe \datasetname along two dimensions: how it was built and what it contains. Section \ref{sec:dfconstruction} covers data provenance and the anonymization pipeline; Section \ref{sec:dfanalysis} provides the statistical properties that characterize this domain and distinguish it from standard B2C datasets.

\subsection{Dataset Construction}
\label{sec:dfconstruction}

The transactions in \datasetname were placed to purchase, maintain, and service industrial machinery across continents, spanning Europe, North and South America, Asia, and Africa, reflecting the heterogeneous, geographically distributed nature of many real B2B supply chains. 
Since the underlying transactional records are commercially sensitive and cannot be released in raw form, we processed them through a multi-step anonymization pipeline designed to enable public release while preserving the structural and temporal integrity of the data \cite{majeed2020anonymization, gadotti2024anonymization}.
All identifiers (e.g., customer IDs, item codes, machine reference) were replaced with randomly generated unique codes via persistent UUID-based mapping\footnote{\url{https://datatracker.ietf.org/doc/html/rfc9562.html}}, ensuring consistency across years.
Company names were removed entirely, but we inferred the geographical regions from the original records.
Textual descriptions of items, machines, and product models were encoded using a pre-trained sentence embedding model (\textit{\href{https://huggingface.co/sentence-transformers/all-MiniLM-L6-v2}{all-MiniLM-L6-v2}}) and subsequently quantized via FAISS Product Quantization~\cite{douze2025faiss}, making these original texts irrecoverable while retaining semantic structure.
Order dates were shifted by a fixed temporal offset, fully preserving the sequential and seasonal dynamics of the data without exposing the original time window. As a consequence of this offset, some of the resulting order dates fall in calendar years that have not yet occurred; this is solely an artifact of the anonymization shift and does not indicate that the corresponding data were inferred and generated synthetically for the future.
As this anonymization pipeline follows established, standard procedures \cite{majeed2020anonymization, gadotti2024anonymization}, it does not compromise the analytic value of the data; rather, it can be consistently applied to other B2B procurement sources, so that future datasets anonymized under the same procedures would remain directly comparable to \datasetname. 
The resulting dataset is distributed as semicolon-separated files, one per year. The features are summarized in Table~\ref{tab:feature}.

\setlength{\tabcolsep}{3pt}
\begin{table}[h]
    \centering
    \caption{\datasetname dataset features}
    \label{tab:feature}

    \noindent
    \begin{tabular}{@{}lp{5.4cm}@{}}
    \toprule
    \textbf{Feature} & \textbf{Description}\\
    \midrule
         \texttt{ORDER\_ID} & Anonymized identifier for each order \\
         \texttt{CUSTOMER\_ID} & Unique anonymized identifier for each customer \\
         \texttt{REQUEST\_DATE} & Transaction date, time-shifted to ensure anonymity \\
         \texttt{ITEM\_ID} & Unique anonymized identifier for each  part \\
         \texttt{PROJECT\_ID} & Unique anonymized identifier for the customer-specific project name associated with the order \\
         \texttt{LINE\_ID} & Unique anonymized identifier for production line \\
         \texttt{MACHINE\_ID} & Unique anonymized identifier for each machine \\
         \texttt{PRODUCT\_MODEL\_ID} & Unique anonymized identifier for each machine model \\
         \texttt{LOCATION} & Macro-region of the customer (e.g., Southern Europe, North America) \\
         \texttt{PRICE\_EXACT} & Unit price of the ordered item \\
         \texttt{ITEM\_DESCRIPTION} & Quantized embedding of the item description \\
         \texttt{PROJECT\_DESCRIPTION} &  Quantized embedding of the project description \\
         \texttt{MACHINE\_DESCRIPTION} &  Quantized embedding of the machine description \\
         \texttt{PRODMODEL\_DESCRIPTION} &  Quantized embedding of the product model description \\
    \bottomrule
    \end{tabular}
    \end{table}

\subsection{Dataset Analysis}
\label{sec:dfanalysis}
The dataset includes features that enable us to investigate key problems in B2B RS, including temporal dynamics and seasonality, repeat-purchase behavior, popularity biases, or price effects~\cite{Ren2019RepeatNet,bhagat2018buy,Zheng2020Price,Guo2023PriceAware,jannach2017session,debiasio2023economic,chen2023bias}. To characterize the distinctive properties of \datasetname, we conduct a set of quantitative analyses along three dimensions: popularity, temporal, and repeat purchase behavior. Table \ref{tab:overview} reports the key statistics of the dataset in these respects. All statistics in Table~\ref{tab:overview} and in the remainder of the paper refer to the 219 customers used in our experiments. The released files additionally contain 19 customers with fewer than three interactions each, who together account for 22 additional interactions. These customers cannot be used under the LOO protocol (Section~\ref{sec:setup}) but are kept to support other research questions and keep their identifiers stable in future versions of the dataset. The \href{https://zenodo.org/records/19492687}{complete release} thus comprises 238 customers, 285,941 interactions, 21,143 items, 24,532 orders, and 3,409 machines. Our key observations are as follows. First, the scale of \datasetname differs inherently from B2C counterparts: 285,919 interactions generated by only 219 client companies over six years would be considered modest by B2C standards, where platforms normally record millions of interactions from hundreds of thousands of users. This low interaction volume, however, is a structural property of the B2B domain under consideration; industrial procurements are infrequent and driven by operational necessity rather than impulse or preference. Second, the user-item ratio is highly asymmetric: 219 client companies interact with a catalog of over 21,000 parts, resulting in a sparsity of 93.82\%. While high sparsity is common in RS datasets, here it carries a different meaning than in B2C settings: it does not reflect random exploration of a large catalog, but rather the operational specificity of each client, whose purchases are constrained by the machinery they own and maintain. Third, despite this sparsity, purchasing behavior is remarkably consistent: high repeat-customer and item-repeat-purchase rates indicate that clients mainly reorder items they have purchased before, rather than exploring new ones in the catalog. Finally, the average basket size of 11.66 items per order reveals that B2B transactions are inherently multi-item events, driven by coordinated maintenance activities rather than individual purchasing decisions.

\begin{table}[h]
    \centering
    \caption{Dataset Statistics}
    \label{tab:overview}
    \begin{tabular}{@{}lr}
    \toprule
    \textbf{Statistic} & \textbf{Value}\\
    \midrule
    \multicolumn{2}{@{}l}{\textbf{\textit{Count statistics}}} \\
        Total interactions (order lines) & 285 919 \\
        Total unique orders & 24 512 \\
        Unique customers & 219 \\
        Unique items & 21 134 \\
        Unique machines & 3 397 \\
        (\emph{Sparsity} & \emph{93.82\%})\\
    \midrule
    \multicolumn{2}{@{}l}{\textbf{\textit{Average order statistics}}} \\
        Avg.\ orders per customer & 111.93 \\
        Avg.\ items (Basket size) per order & 11.66 \\
        Avg.\ interactions per item & 13.53 \\
    \midrule
    \multicolumn{2}{@{}l}{\textbf{\textit{Seasons \& Repeat Purchases}}} \\
        Time span & Six years\\
        Repeat customer rate & 87.21\%\\
        Item repeat purchase rate & 74.47\%\\
    \bottomrule
    \end{tabular}
\end{table}

\begin{figure}
    \centering
    \includegraphics[width=\columnwidth]{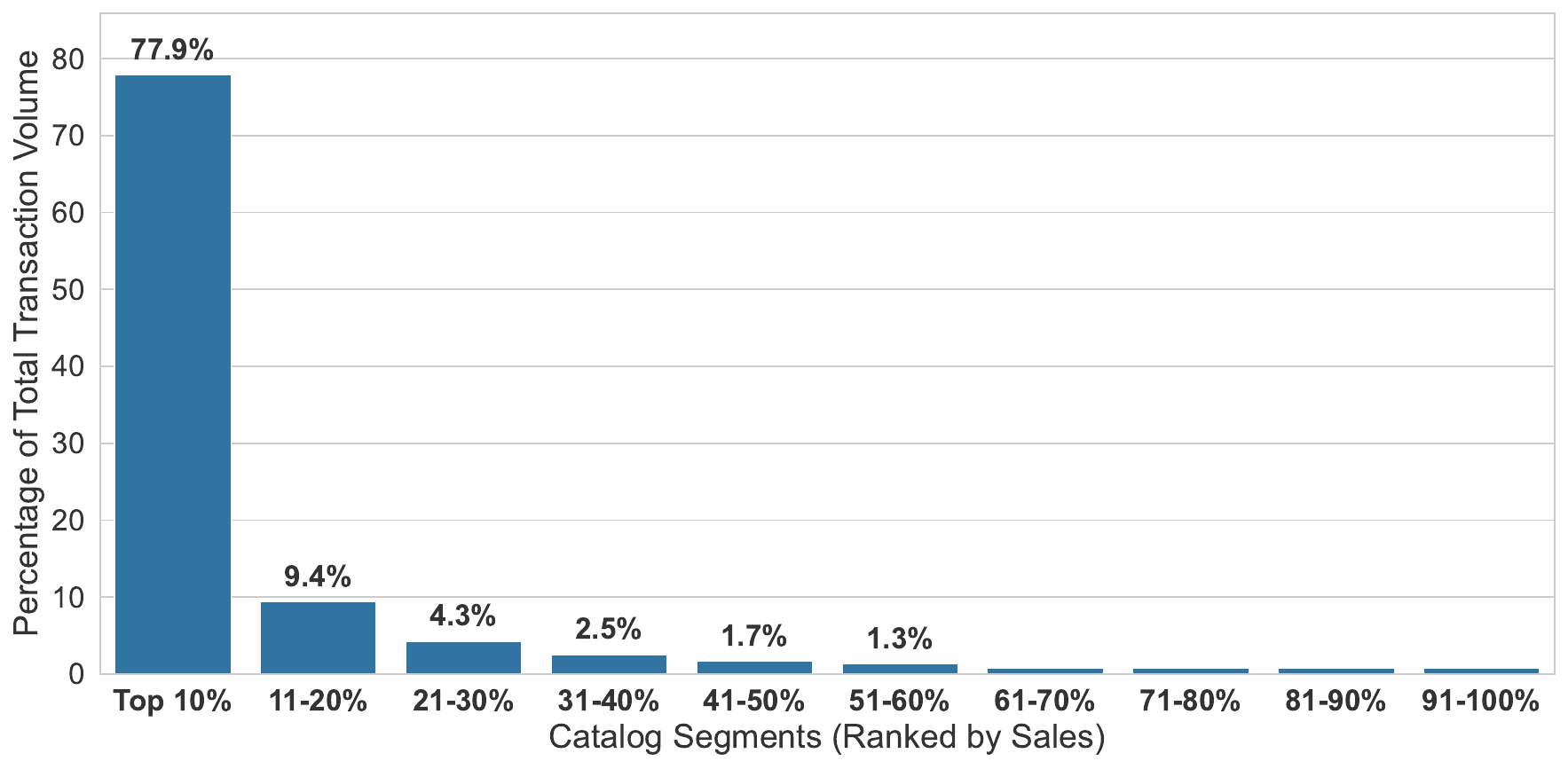}
    \includegraphics[width=\columnwidth]{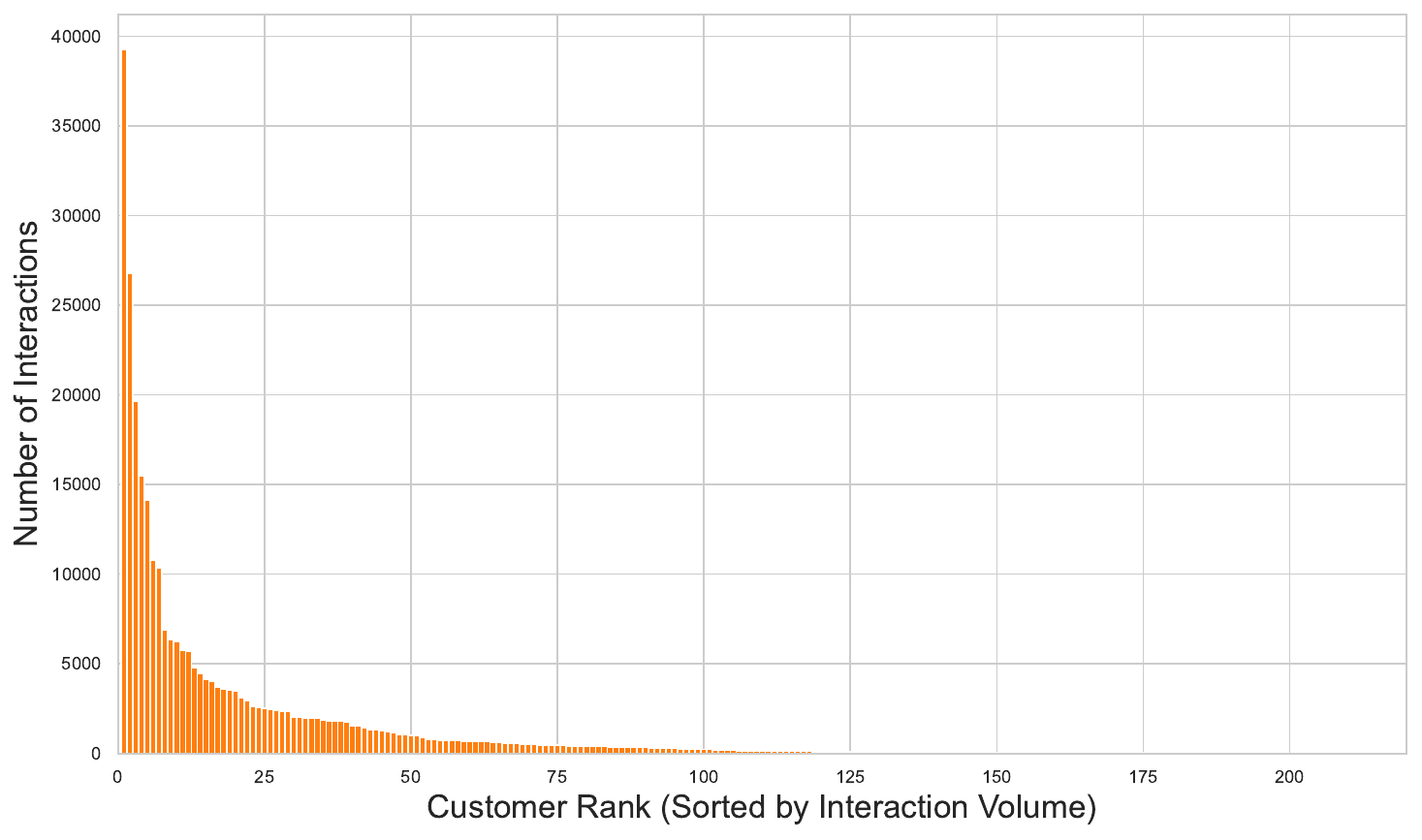}

    \caption{(Top) Sales concentration across catalog deciles: the top 10\% of items account for 77.9\% of total interactions. (Bottom) Customer interaction imbalance: a small fraction of clients drives the majority of interaction volume.}
    \label{fig:popularity}
\end{figure}

\begin{figure}
    \centering
    \includegraphics[width=\columnwidth]{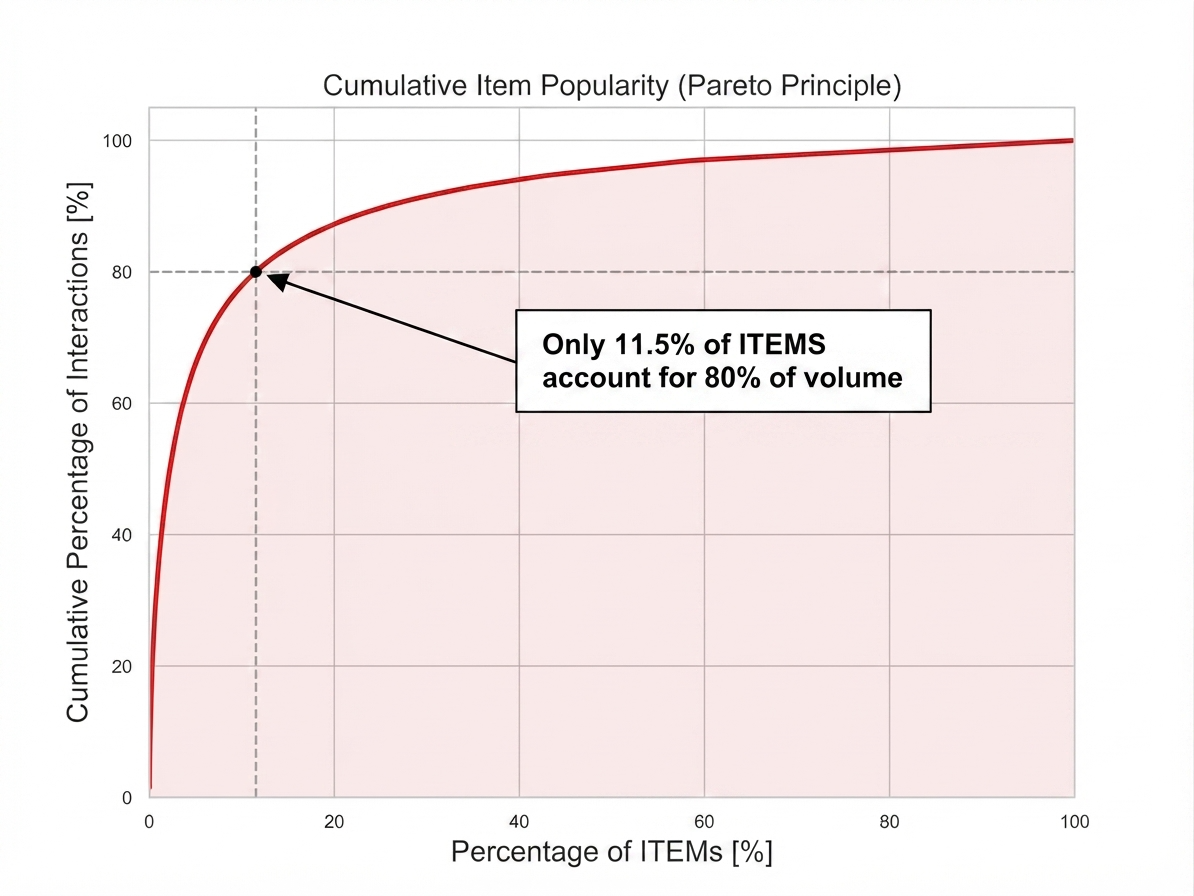}
    \includegraphics[width=\columnwidth]{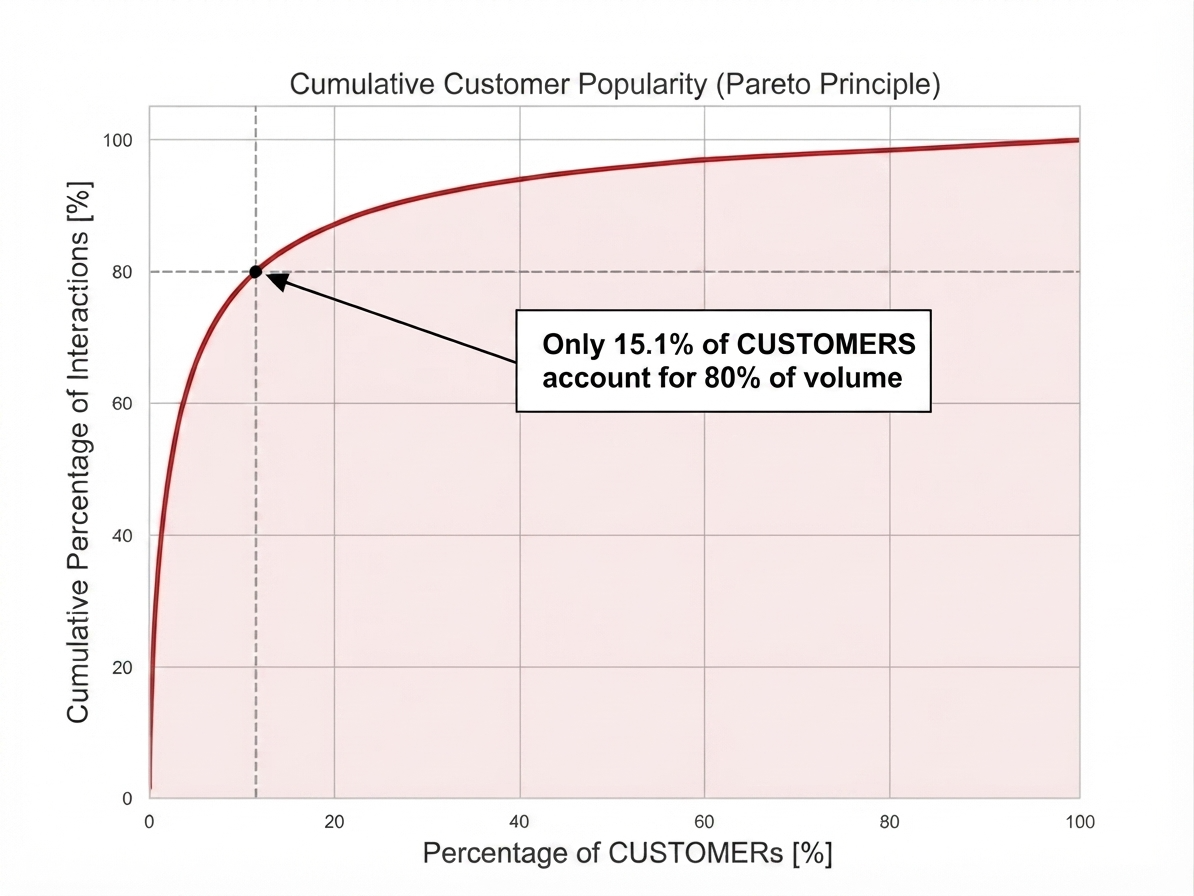}
    \caption{Cumulative distribution of interactions across items (top) and customers (bottom), following a Pareto-like pattern: 11.5\% of items and 15.1\% of customers each account for 80\% of total interaction volume.}
    \label{fig:pareto}
\end{figure}

\paragraph{Popularity analysis}
As shown in Figure~\ref{fig:popularity}, purchasing activity in \datasetname is heavily skewed. The top 10\% of the items account for 77.9\% of total transaction volume, and only 11.5\%  of the items generate 80\% of all interactions. About 42\% of catalog items were ordered only once over the entire six-year period, and 74.4\% were ordered fewer than six times. On the customer side, the distribution is equally imbalanced. About 15\% of clients drive 80\% of sales volume, i.e., a small group of high-frequency buyers dominates procurement activity. Figure \ref{fig:pareto} visualizes this concentration for both dimensions through the corresponding cumulative distributions. 
This pattern reflects the structure of industrial machine parts catalogs, where a small set of critical components is replaced regularly (e.g., related to the lifetime of the machine part) while the vast majority of items serve highly specific, infrequent maintenance needs. This is consistent with the nature of industrial maintenance, where a small set of standardized components, such as screws, bolts, seals or filters, are compatible with, and therefore repeatedly purchased across, multiple machines and clients, while more specialized parts are tied to specific equipment and used far less frequently. 

\begin{figure}
        \centering
        \includegraphics[width=\columnwidth]{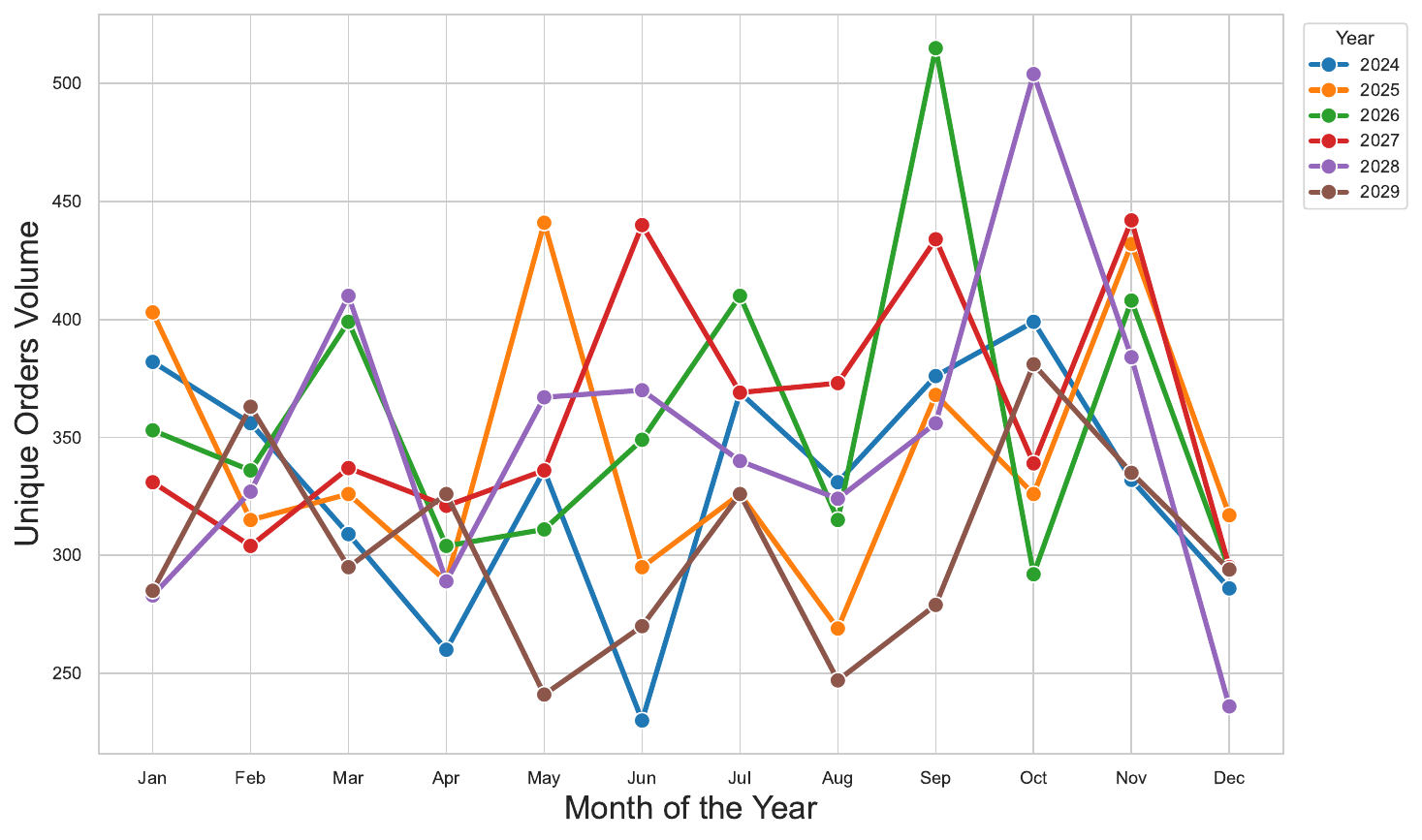}
        \caption{Seasonality: Orders per Month}
        \label{fig:seasonality}
    \end{figure}

\paragraph{Temporal Dynamics} Figure~\ref{fig:seasonality} illustrates the monthly order volume across all six years. A recurring seasonal pattern is visible, with a consistent peak in the September--November periods and troughs in the summer months. 

This temporal regularity is confirmed quantitatively: the Mutual Information~\cite{kraskov2004estimating} between sales volume and month reached 0.503 bits\footnote{Details of these calculations are provided in the \href{https://github.com/Infraste03/B2B-Parts-Rec}{online material.}}, indicating that the month of the year may be a strong and reliable predictive signal for demand ~\cite{tellis1988price}. Crucially, this seasonality is not driven by price incentives. A log-log OLS regression \cite{dougherty2011introduction} yields a price elasticity of $\beta_1 = -0.069$, confirming highly inelastic demand: price changes have a negligible impact on purchase volume.
This is further supported by a Granger causality test~\cite{granger1969investigating,shojaie2022granger} on the daily, first-differences sales and price series with a 7-day lag ($p = 0.768$), indicating that past price variations do not help predict future sales. A near-zero mutual information ($\text{MI} = 0.008$ bits) between sales volume and discounts, where a discount is defined as a transaction priced below an item's modal price, confirms this lack of a relationship.
Together, these results suggest that B2B machine parts procurements follow operational schedules rather than market dynamics, a fundamental difference from B2C settings where sales and discounts could be the primary demand drivers.

\begin{figure}
    \centering
    \includegraphics[width=0.90\linewidth]
    {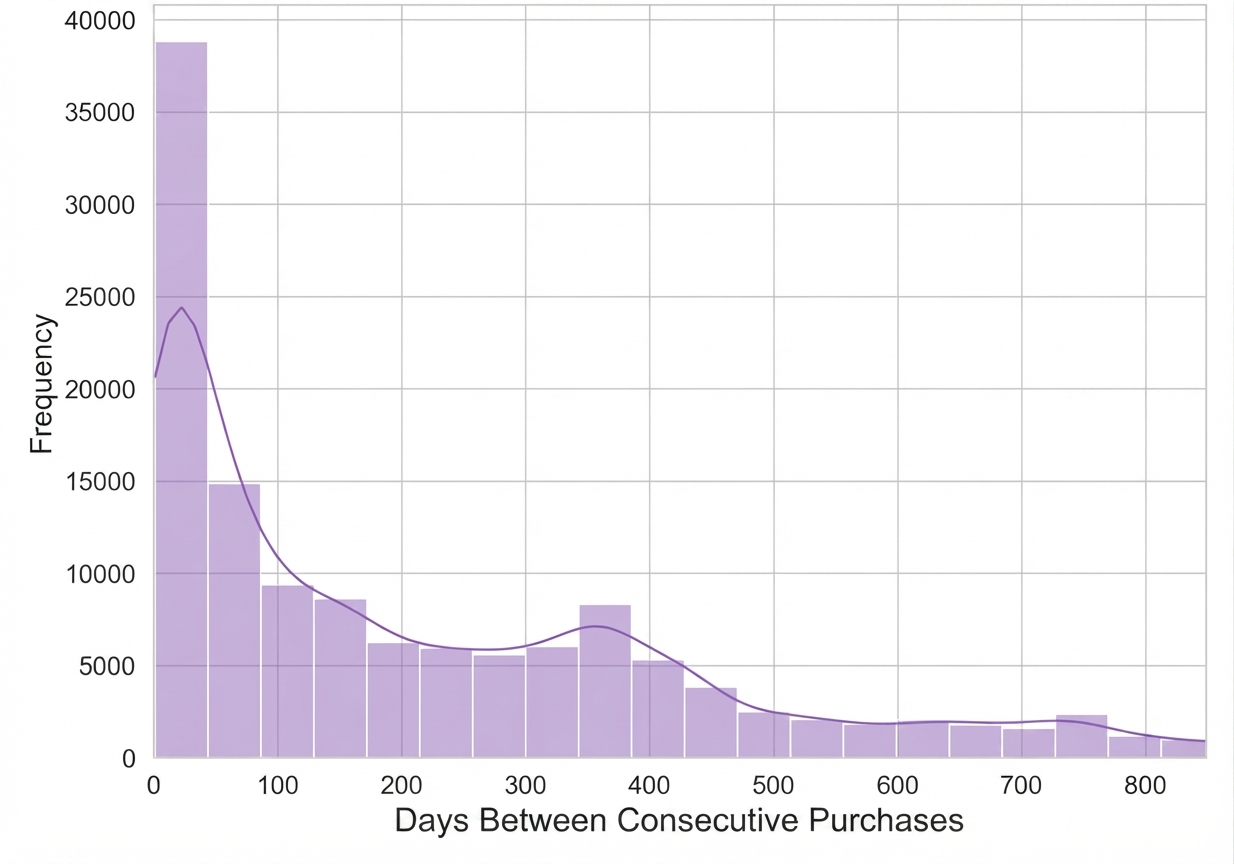}
    \caption{Distribution of Item Repurchase Cycles}
    \label{fig:Repurchase}
\end{figure}

\paragraph{Repeat Purchase Behavior}
A defining characteristic of the dataset is the dominance of repeat purchase: 74.47\% of all transactions represent a customer re-ordering a previously purchased item, and the repeat customer rate, defined as the fraction of customers who re-ordered at least one previously purchased item, reaches 87.21\%. Figure~\ref{fig:Repurchase} reveals the temporal structure underlying this behavior. The distribution of days between consecutive purchases of the same item by the same customer is strongly right-skewed, with a sharp peak in the 0-100 day range and a long tail extending beyond 700 days. This indicates that while most repurchases occur within a few months, a non-negligible fraction follows longer maintenance cycles spanning one to two years. Repurchase cycles may therefore reflect deterministic operational schedules tied to machine usage and confirm that B2B procurement is fundamentally dominated by re-ordering rather than discovery, a structural property with direct implications for model design. Given the specialized and stable client base, anticipating recurring needs is more critical than driving the exploration of new items, and recommendation models in this domain should therefore prioritize loyalty and purchase over novelty.

\section{Reproducible Framework \& Experiments}
\label{sec:experiments}
In addition to the dataset and the analyses in the previous section, we provide \emph{(i)} a reproducible framework to benchmark current and future recommendation models and \emph{(ii)} evidence that the dataset contains important signals that can be leveraged for improved recommendations. Section~\ref{sec:setup} details the framework's data splitting strategies, evaluation metrics, and the framework's suite of baseline models. Section~\ref{sec:twostage} then presents \textit{\faser}, the two-stage hybrid approach that we developed to demonstrate that explicitly incorporating B2B-specific contextual features, which classical sequential models do not account for, can improve over these baselines.

\subsection{Framework Design: Evaluation Methodology and Baselines}
\label{sec:setup}

\paragraph{Sequence Construction.} Each order line, i.e., one item within one order, is processed as one interaction, and each customer's interactions are sorted chronologically by \texttt{REQUEST\_DATE}. Since items within the same order share the same date, we retain their original sequence within the order to reflect the interactive process by which customers add items. We then split the data at the interaction level, as is common in next-item recommendation, allowing sequential models to be benchmarked without modification. When an item is predicted, the input therefore includes the customer's purchase history and any preceding items of the current order. These co-purchased items constitute available context rather than leaked information: the setting corresponds to a system that suggests additional items while the buyer composes an order, a particularly relevant use case given the average order size of 11.66 items. No interaction from a later date enters the input, and all models receive the same sequences. Predicting entire future orders (next-basket recommendation) is a different task, which can be studied using the \texttt{ORDER\_ID} field included in the release (Section~\ref{sec:limitations}).

\paragraph{Data Splitting} 
The choice of data splitting strategy is a frequently overlooked methodological factor that can substantially affect reported performance and the relative ranking of recommendation models, even with the same dataset and metrics ~\cite{meng2020exploring}. To avoid relying on a single, potentially favorable protocol, we evaluate all models under two complementary strategies. The \textbf{Leave-One-Out (LOO)} method uses the last interaction of each user for testing, the second-to-last for validation, and the rest for training, preserving the sequential structure of individual purchase histories. This protocol is widely adopted in the sequential recommendation literature ~\cite{tan2016improved, kang2018self, sun2019bert4rec}, allowing our results to be compared against a broad range of prior work.
\textbf{Temporal Splitting} partitions all users' interaction chronologically, assigning the first 70\% to training, the next 15\% to validation, and the final 15\% to testing.
Unlike LOO, this protocol enforces a shared, global time boundary across all users, avoiding the leakage of future evidence into training ~\cite{meng2020exploring}.
Together, the two protocols capture different perspectives: LOO evaluates the model's ability to predict the next single purchase for each customer, while the temporal tests generalization under a time-aware evaluation scenario.

\paragraph{Evaluation Metrics}
We use Recall@20 and NDCG@20 as primary evaluation metrics, computed by ranking each held-out item against the full catalog rather than against a sampled set of negatives, to avoid the known biases that sampled evaluation can introduce~\cite{krichene2020sampled}.

\paragraph{Baseline Models}
The framework incorporates several sequential recommendation models and a popularity baseline, all implemented with RecBole~\cite{zhao2021recbole}:
 FPMC~\cite{rendle2010factorizing}, GRU4Rec~\cite{tan2016improved}, NARM~\cite{li2017neural}, NextItNet~\cite{yuan2019simple}, BERT4Rec~\cite{sun2019bert4rec}, SASRec~\cite{kang2018self}, and FDSA~\cite{zhang2019feature}. This selection covers the main sequential recommendation paradigms. 
Given the frequency of repeat purchases in \datasetname, as discussed in Section \ref{sec:dfanalysis}, we additionally include RepeatNet~\cite{Ren2019RepeatNet}, a repeat-aware sequential model, in our framework. RepeatNet was originally designed in the context of B2C recommendations. Including the model in our framework helps us assess whether performance gains can be obtained by explicitly modeling repeat behavior with RepeatNet also in a B2B setting.

\subsection{\faser: A Feature-Augmented Sequential Ranking Approach}
\label{sec:twostage}

\paragraph{Goal} The hybrid approach presented in this section, which we refer to as \textit{\faser} (\emph{Feature-Augmented Sequential Ranking}), is designed as a proof-of-concept that the B2B-specific contextual features motivated by the domain characteristics identified in Section~\ref{sec:dfanalysis} can help to improve recommendation quality beyond what sequential models capture on their own. If such a basic hybrid approach is successful and able to outperform meticulously tuned existing sequential models, this furthermore suggests a concrete direction for future and more elaborate model designs in this domain.

\paragraph{Architecture} \textit{\faser} combines a sequential model with a gradient-boosting re-ranker in a two-stage architecture, inspired by~\cite{bauer2024hybrid}:
\begin{itemize}
    \item \emph{Stage 1 (Candidate Generation):} \textbf{SASRec}, the best-performing sequential model in our benchmark, returns a set of top-$k = 200$ candidate items per interaction from the full catalog.
    \item \emph{Stage 2 (Rescoring):} A \textbf{LightGBM LambdaRank} model re-scores the $200$ candidates using a set of B2B-specific engineered features.
\end{itemize}

\paragraph{Feature Set} Our feature set covers four categories, motivated by our data analysis in Section~\ref{sec:dfanalysis}:
\begin{description}
    \item[B2B Compatibility] Binary and count features encoding whether an item has been co-observed with the current machine or product model in training.
    \item[Recency \& Frequency] Features capturing the user's repurchase cycle for each candidate item.
    \item[Global] Item-level popularity and per-item machine coverage (i.e., the number of distinct machines on which each item has been installed).
    \item[Price] Price features, included for completeness.
\end{description}

Feature selection was conducted via a within-group AUC analysis and Wilcoxon signed-rank~\cite{woolson2007wilcoxon} with Benjamini-Hochberg FDR correction~\cite{Haynes2013}. Given this feature set and the training data, the LambdaRank objective directly optimizes a ranking metric, making it well-suited for the task~\cite{burges2010ranknet}. To prevent temporal leakage, all feature statistics are computed exclusively from the train split.

After feature selection, the best-performing configuration has the seven features summarized in Table~\ref{tab:features}. Price-based features were also explored but did not lead to measurable improvements and are therefore not included in the final configuration.\footnote{The complete list of all engineered features, including those discarded during selection, is provided in the online material and in Appendix~\ref{app:features}.}

\begin{table*}[h]
\centering
\caption{Selected features in the best-performing \faser{} configuration.}
\label{tab:features}
\begin{tabular}{@{}lp{12cm}@{}}
\toprule
\textbf{Feature} & \textbf{Description} \\
\midrule
\multicolumn{2}{@{}l}{\textbf{B2B Compatibility}} \\
\textit{\seqsplit{is\_compatible\_with\_current\_machine}} & Whether the item has been observed on the current machine in training \\
\textit{\seqsplit{item\_machine\_support}} & Count of item-machine co-occurrences in training \\
\textit{\seqsplit{item\_prodmodel\_support}} & Count of item-product model co-occurrences in training \\
\textit{\seqsplit{is\_same\_product\_model\_as\_last}} & Whether the candidate belongs to the same product model family as the user's immediately preceding purchase \\
\midrule
\multicolumn{2}{@{}l}{\textbf{Recency \& Frequency}} \\
\textit{\seqsplit{days\_since\_last\_purchase\_same\_item}} & Time elapsed since the user last purchased this specific item \\
\textit{\seqsplit{user\_item\_freq\_hist}} & Cumulative frequency of the user purchasing this specific item \\
\midrule
\multicolumn{2}{@{}l}{\textbf{Global}} \\
\textit{\seqsplit{item\_popularity}} & Item-level popularity, computed exclusively from the train split \\
\bottomrule
\end{tabular}
\end{table*}

\paragraph{Training and Score Combination.} For the results reported next in Section~\ref{sec:results}, we systematically tuned the hyperparameters of \textit{\faser}  via Bayesian optimization with Optuna~\cite{akiba2019optuna} over 30 trials, with early stopping based on NDCG@20 computed over validation groups containing at least one positive target. As with the sequential baselines, results are reported as mean $\pm$ standard deviation over 5 seeds. To produce the final scoring for \textit{\faser}, we combine the two stages via a weighted linear combination of their scores, since SASRec and LightGBM outputs lie on different scales and are not directly comparable. The final score is computed as:
\begin{equation}
    \text{Score}_{\text{final}} = \text{Score}_{\text{SASRec}} + w \times \text{Score}_{\text{LightGBM}},
\end{equation}
where $w$ is selected via grid search on the validation set.

\section{Results}
\label{sec:results}
In this section, we report the computational results for the sequential baselines under both data splitting strategies. Table~\ref{tab:results} shows the main results for the Leave-One-Out protocol, while Table~\ref{tab:results_temporal} reports the baseline results under the Temporal Split.
Additional details on the feature space (Appendix~\ref{app:features}), feature selection statistics (Appendix~\ref{app:feature_selection}), hyperparameter search spaces (Appendix~\ref{app:hpo}), and full significance test statistics (Appendix~\ref{app:significance}) are provided for reproducibility.
For each splitting mode, hyperparameters for all baselines were independently optimized via random search with 20 to 50 trials per model, depending on the size of their hyperparameter space. 
The best hyperparameter configuration for each model is \href{https://github.com/Infraste03/B2B-Parts-Rec}{ reported in the online repository}.
The results that we report later are means $\pm$ standard deviations over 5 runs with different seeds to document the robustness of the reported results.

All computational experiments, including hyperparameter tuning and model training, were run on an HPC cluster\footnote{\url{https://www.hpc.unipr.it/dokuwiki/doku.php?id=start}}, on GPU nodes equipped with dual Intel Xeon E5-2683 v4 CPUs (32 cores in total) and a single NVIDIA Tesla P100 GPU.

\begin{table}[h]
\centering
\caption{Results for the Leave-One-Out Protocol (mean~$\pm$~std). Best results are in bold; second-best results are underlined.}
\label{tab:results}

\begin{tabular}{lcc}
\toprule
\textbf{Model}  & R@20 & N@20 \\
\midrule
FPMC      & 0.1607 ~$\pm$~ 0.0131  & 0.0779 ~$\pm$~ 0.0055 \\
NextItNet & 0.1900 ~$\pm$~ 0.0165 & 0.0991  ~$\pm$~ 0.0062\\
GRU4Rec   & 0.2776 ~$\pm$~ 0.0056 & 0.1620 ~$\pm$~0.0045 \\
RepeatNet & 0.2941 ~$\pm$~ 0.0193 & 0.1532 ~$\pm$~ 0.0121 \\
NARM      & 0.2986 ~$\pm$~ 0.0082 & 0.1686 ~$\pm$~ 0.0071 \\
BERT4Rec  & 0.3078 ~$\pm$~0.0206 & 0.1720  ~$\pm$~ 0.0124 \\
FDSA      & 0.3534 ~$\pm$~ 0.0218 & 0.1857 ~$\pm$~ 0.0072  \\
\underline {SASRec}    & \underline {0.3699 ~$\pm$~ 0.0103} & \underline {0.1950 ~$\pm$~ 0.0085} \\
\midrule
\faser & \textbf{0.424 ~$\pm$~0.003 } & \textbf{0.221  ~$\pm$~0.001  } \\
\bottomrule
\end{tabular}
\end{table}
\begin{table}[h]
\centering
\caption{Results for the Temporal Split Protocol (mean~$\pm$~std.)}
\label{tab:results_temporal}
\begin{tabular}{lcc}
\toprule
\textbf{Model}  & R@20 & N@20 \\
\midrule
FPMC      & 0.2989 ~$\pm$~ 0.0037 & 0.2015 ~$\pm$~ 0.0021 \\
NextItNet & 0.4744 ~$\pm$~ 0.0036 & 0.3318 ~$\pm$~ 0.0016 \\
RepeatNet & 0.4965 ~$\pm$~ 0.0021 & 0.3265 ~$\pm$~ 0.0010 \\
NARM      & 0.5145 ~$\pm$~ 0.0016 & 0.3675 ~$\pm$~ 0.0023 \\
GRU4Rec   & 0.5351 ~$\pm$~ 0.0036 & 0.3916 ~$\pm$~ 0.0025 \\
BERT4Rec  & 0.5659 ~$\pm$~ 0.0008 & 0.4010 ~$\pm$~ 0.0002 \\
FDSA      & 0.5683 ~$\pm$~ 0.0005 & 0.3868 ~$\pm$~ 0.0011 \\
\underline {SASRec}   & \underline { 0.5923 ~$\pm$~ 0.0010 } &  \underline {0.4014 ~$\pm$~ 0.0007} \\ \midrule
\faser    & \textbf{0.6224 ~$\pm$~ 0.0004} & \textbf{0.4182 ~$\pm$~ 0.0015} \\
\bottomrule
\end{tabular}
\end{table}

\paragraph{Leave-One-Out Results}
Under the LOO protocol (Table \ref{tab:results}) SASRec achieves the strongest performance \emph{among the baselines} on both metrics, confirming that self-attention over purchase histories is well-suited for the repetitive, ordered nature of B2B procurements. FDSA and BERT4Rec follow closely behind. NARM and RepeatNet obtain comparable, intermediate performance: RepeatNet achieves a higher Recall@20 than GRU4Rec, NextItNet, and FPMC, reflecting the strong repeat-purchase orientation of \datasetname, although its NDCG@20 value is slightly below GRU4Rec's and NARM's, suggesting that repeat-aware modeling helps retrieve previously purchased items within the top-20 but does not necessarily rank them at the very top. Markov-chain-based FPMC performs substantially worse than all other models, suggesting that long-range sequential dependencies matter more than first-order transitions in this domain. Overall, however, \textit{\faser} outperforms all baselines and exhibits the strongest results. Specifically, it improves Recall@20 over SASRec by about 15\% ($p < 0.01$), while NDCG@20 shows a smaller positive trend of about 7\%. This result confirms that considering the B2B-specific features of our dataset can improve recommendation quality beyond what sequential models capture on their own.

\paragraph{Temporal Split Results}
Under the Temporal Split (Table~\ref{tab:results_temporal}), the overall ranking of models is largely preserved, with SASRec again performing best among the baselines and FPMC worst.  Two shifts are worth noting. First, FPMC improves from R@20 = 0.161 under LOO to R@20 = 0.299 under the Temporal Split, a considerably larger \emph{relative} jump than for any other model. Second, RepeatNet's relative position changes: while it outperforms GRU4Rec on Recall@20 under LOO, it falls behind both GRU4Rec and NARM under the Temporal Split. This observation supports prior findings that the choice of data splitting strategy is a confounding variable that can affect reported performance and the relative ranking of models~\cite{meng2020exploring}, further motivating our decision to report both protocols rather than relying on a single one. Overall, \textit{\faser} is outperforming the baselines also under the Temporal Split. While sequential baselines already achieve higher absolute performance, \textit{\faser} still yields a smaller but statistically significant improvement over SASRec, with Recall@20 increasing by about 5\% and NDCG@20 by about 4.6\% (both $p < 0.0001$). The fact that \textit{\faser} outperforms SASRec under both protocols confirms that the benefit of encoding B2B-specific contextual features is not an artifact of the evaluation protocol, but a consistent signal across both settings.

\paragraph{Robustness to Within-Order Context.} As described in Section~\ref{sec:setup}, the input sequence may contain items of the current order. To verify that \faser's gains do not stem from these co-purchased items, we repeated the LOO evaluation, removing all items of the current order, identified via \texttt{ORDER\_ID}, from the input sequence of SASRec and from the history-based features of \faser, which also makes the evaluation independent of the ordering of items within an order. We left the trained models unchanged and re-tuned the late-fusion weight $w$ on the masked validation set. Performance, as expected, decreases since predicting an item without knowing the rest of the order is a harder task. Nevertheless, \faser clearly outperforms the Stage-1 SASRec model for all five seeds, with Recall@20 $= 0.234 \pm 0.009$ vs.\ $0.146$ and NDCG@20 $= 0.130 \pm 0.004$ vs.\ $0.081$. This confirms that the benefit of the B2B-specific features does not depend on the within-order context. 

\paragraph{Ablation Analysis of \faser}
To isolate the contribution of each feature category introduced above, we trained six variants of the Stage 2 re-ranker, each using a different subset of feature categories, while keeping Stage 1 (SASRec) and the LightGBM hyperparameters fixed to those tuned for the final configuration (Section~\ref{sec:twostage}). For each variant and each protocol, the late fusion weight $w$ was independently re-tuned via grid search on the validation set, maximizing Recall@20, and results are reported on the corresponding test set. Table~\ref{tab:ablation} summarizes the outcome under both the LOO and Temporal Split protocols.

The configuration combining B2B Compatibility with Recency \& Frequency features, corresponding to the seven features listed in Table~\ref{tab:features}, achieves the highest Recall@20 and NDCG@20 under both protocols, and is therefore adopted as \textit{\faser{}}'s final configuration. Compatibility features alone already yield a substantial improvement over SASRec, confirming that machine- and product-model-level constraints are the dominant signal. A feature-importance analysis of the final model further shows that the feature counting item-machine co-occurrences in training (\textit{\seqsplit{item\_machine\_support}})  contributes roughly twice the gain of the next most important feature, the binary flag indicating whether the item has previously been observed on the current machine (\textit{\seqsplit{is\_compatible\_with\_current\_machine}}). Recency and frequency features provide additive value on top of compatibility, capturing the reorder-cycle signal that compatibility features alone do not encode. In contrast, price features alone yield essentially no improvement over the SASRec baseline under either protocol, consistent with the price inelasticity discussed in Section~\ref{sec:dfanalysis}: procurement decisions in this domain appear to be driven by operational and technical constraints rather than market or budget dynamics.

We also tested adding quantized item description embeddings to the final feature set. Under LOO, this yields practically identical results over the same five seeds (Recall@20 $= 0.423 \pm 0.004$ and NDCG@20 $= 0.222 \pm 0.002$, vs. \ $0.424 \pm 0.003$ and $0.221 \pm0.001$ for \faser{}), so we retained the simpler configuration. This is expected from the two-stage design of \faser{}: the re-ranker only reorders SASRec's candidates, which are unlikely to include the low-frequency items for which content information would be most useful. The embeddings remain available in the released pre-processed data, so the alternative configuration can be tested without regenerating the data.

\begin{table}[h]
\centering
\caption{Ablation over feature-group combinations.}
\label{tab:ablation}

\begin{tabular}{@{}p{3.9cm}cc cc@{}}
\toprule
& \multicolumn{2}{c}{\textbf{LOO}} & \multicolumn{2}{c}{\textbf{Temporal Split}} \\
\cmidrule(lr){2-3} \cmidrule(lr){4-5}
\textbf{Feature Set} & R@20 & N@20 & R@20 & N@20 \\
\midrule
SASRec only (baseline) & 0.3699 & 0.1950 & 0.5923 & 0.4014 \\
\midrule
B2B Compat.+ Rec./Freq \textit{(\faser)} & \textbf{0.4247} & \textbf{0.2193} & \textbf{0.6228} & \textbf{0.4197} \\
B2B Compat. + Price & 0.4201 & 0.2189 & 0.6220 & 0.4168 \\
B2B Compat. only & 0.4201 & 0.2149 & 0.6221 & 0.4167 \\
Recency/Freq only & 0.4110 & 0.2069 & 0.6021 & 0.3990 \\
Global only & 0.3836 & 0.2057 & 0.5933 & 0.4019 \\
Price only & 0.3699 & 0.1950 & 0.5932 & 0.4021 \\
\bottomrule
\end{tabular}
\end{table}

\paragraph{Popularity Baseline} Given the skewed popularity distribution in the data, we also explored pure popularity-based recommendation baselines with different time horizons (e.g., last 14/30/90/365 days). Table~\ref{tab:popularity_windows} reports the results under both protocols. Under LOO, performance is low across all windows and does not improve monotonically with the window size, peaking at 30 - 60 days (Recall@20 = 0.0411) and declining for longer windows. Under the Temporal Split, performance is consistently higher and increases with window size up to 180 days. In both cases, however, all popularity-based configurations remain almost an order of magnitude worse than \textit{\faser} (Table~\ref{tab:results}), supporting our hypothesis that B2B procurements are driven by customer-specific operational needs rather than global item trends.

\begin{table}[h]
\centering
\caption{Popularity baseline results across time windows, compared to \faser{} (LOO vs.\ Temporal Split).}
\label{tab:popularity_windows}
\begin{tabular}{llcccc}
\toprule
& & \multicolumn{2}{c}{\textbf{LOO}} & \multicolumn{2}{c}{\textbf{Temporal Split}} \\
\cmidrule(lr){3-4} \cmidrule(lr){5-6}
\textbf{Model} & \textbf{Window} & R@20 & N@20 & R@20 & N@20 \\
\midrule
\multirow{6}{*}{Popularity Baseline}
& 14 Days  & 0.0365 & 0.0168 & 0.0645 & 0.0277 \\
& 30 Days  & \underline{0.0411} & \underline{0.0155} & 0.0755 & 0.0345 \\
& 60 Days  & 0.0411 & 0.0134 & 0.0812 & 0.0369 \\
& 90 Days  & 0.0274 & 0.0082 & 0.0869 & 0.0382 \\
& 180 Days & 0.0274 & 0.0083 & \underline{0.0965} & \underline{0.0418} \\
& 365 Days & 0.0274 & 0.0089 & 0.0948 & 0.0423 \\
\midrule
\faser & -- & \textbf{0.424} & \textbf{0.221} & \textbf{0.6224} & \textbf{0.4182} \\
\bottomrule
\end{tabular}
\end{table}

\paragraph{Discussion}
Our experimental results provide clear evidence that our novel B2B dataset indeed comprises relevant features that can further improve the performance of modern recommendation models. We demonstrate this by combining a baseline model, SASRec, with a feature engineering approach, resulting in a hybrid recommendation method inspired by~\cite{bauer2024hybrid}. We emphasize that the proposed hybrid should be understood as a proof of concept rather than as a primary technical contribution. Instead, our experimental analysis is intended to stimulate further research on B2B recommendation scenarios, potentially leading to more sophisticated architectures that leverage the dataset's B2B-specific features even more effectively than \textit{\faser}.
In this sense, in addition to a demonstration of the value of B2B-specific signals, \textit{\faser} also establishes a concrete, reproducible baseline for future work on \datasetname to match and outperform. 

\section{Limitations}
\label{sec:limitations}

We acknowledge the following main limitations of this work. First, \datasetname originates from a single industrial sector (food and beverage manufacturing). While we argue that the underlying procurement dynamics, recurring maintenance-driven demand, machine compatibility constraints, and long-term client-supplier relationships are representative of B2B purchasing across domains, extending this dataset with data from other B2B procurements remains one of our primary future goals. Despite this current limitation, we are confident that our dataset helps further establish B2B transactions as a new research field within the RS community.
Second, our evaluation relies on Recall@20 and NDCG@20, which are standard ranking accuracy metrics but do not directly capture operationally relevant outcomes for B2B procurement, such as stockout prevention or maintenance downtime. We view the design of such business-oriented metrics as a valuable direction for future benchmarking work in this domain. 
Third, \datasetname comprises a comparatively small number of customers, which is a structural property of B2B supplier relationships. Individual histories are, however, long (median of 144 interactions over six years); deep sequential models clearly outperform simpler ones, and model rankings are largely consistent across protocols and seeds. Nevertheless, a larger customer base will be needed to further assess generalization.
Fourth, our benchmark follows the next-item setting, in which each order line is predicted individually; predicting entire future orders (next-basket recommendation) is not evaluated, although the released \texttt{ORDER\_ID} field directly supports it. Similarly, we do not provide a dedicated cold-start analysis, although about 42\% of the items were ordered only once. Since the present study focuses on introducing the dataset and demonstrating its usefulness, we leave both evaluations to future work.

\section{Conclusion and Future Work}
\label{sec:conclusion}
We introduced \datasetname, to the best of our knowledge, the first publicly available dataset for RS research in the industrial machine parts domain. Through a rigorous anonymization pipeline, we released  24,512 real-world orders with 285,919 order lines spanning six years, preserving the structural, temporal, and contextual integrity of data while ensuring full privacy compliance.
Our analysis reveals several marked differences between B2B industrial procurement and standard B2C benchmarks: recurring seasonality driven by maintenance cycles rather than market dynamics, and a dominance of repetitive purchases over item discovery, making \datasetname a challenging and distinctive dataset for RS research. 
Our experiments show that sequential models are well-suited for this domain, with SASRec consistently achieving the strongest performance across both evaluation protocols.

\textit{\faser}, the proposed two-stage hybrid approach, demonstrates that explicitly encoding B2B-specific contextual features, motivated by the domain characteristics identified in our paper, yields a measurable performance improvement over sequential baselines alone. This result indicates that future modeling efforts in this domain should consider the exploitation of B2B-specific signals within novel architectural solutions.

\datasetname opens several directions for future research. First, the structural properties identified in this work suggest that standard collaborative filtering assumptions may not be sufficient for this domain and motivate the development of more specialized architectures: compatibility-aware models that explicitly exploit machine-item relationships, temporally-aware approaches that capture maintenance cycles and seasonal demand patterns, and repeat-purchase-specific models that build directly on the strong repeat behavior characterizing this dataset. Second, the average basket size of 11.66 items per order indicates that B2B procurement is naturally a multi-item, basket-level problem; extending our benchmark to basket-aware evaluation protocols is a promising direction. Third, the substantial fraction of items purchased only once over the six-year span points to cold-start recommendation as a relevant, underexplored challenge in this domain; evaluating models stratified by customer history length and item frequency, and exploiting the released description embeddings in the candidate-generation stage, e.g., through a content-aware retrieval model, rather than only in the re-ranker, are promising directions. Finally, as noted earlier, standard ranking accuracy metrics may not fully capture the operational value of B2B recommendations. Developing suitable evaluation protocols that reflect business-relevant outcomes and price- and profit-awareness is therefore an important direction for future benchmarking work in this domain.

\section{Acknowledgments}
This research was funded in part by the Austrian Science Fund (FWF) 10.55776/COE12. For open access purposes, the author has applied a CC BY public copyright license to any author accepted manuscript version arising from this submission. F. Stefano is supported by the Italian Ministry of University and Research (MUR) under the National Recovery and Resilience Plan (NRRP), Mission 4, Component 2, Investment 3.3, CUP D92J24000370004, funded by the European Union - NextGenerationEU. This research benefits from the University of Parma, Italy, High Performance Computing facility.

\bibliographystyle{ACM-Reference-Format}
\balance
\bibliography{references}

\FloatBarrier
\appendix

\section{Example of the Anonymized Data}
Table~\ref{tab:example_rows} shows three example rows of the released data. Identifiers are anonymized codes, dates are time-shifted, and description fields contain Product Quantization codes (32 codes for item, project, and machine descriptions; 28 for product model descriptions), truncated here for readability.
\begin{table}[H]
\caption{Example rows of the released anonymized data (one row each from 2024, 2027, and 2029).}
\label{tab:example_rows}
\footnotesize
\setlength{\tabcolsep}{3pt}
\begin{tabular}{llll}
\toprule
Feature & Example 1 & Example 2 & Example 3 \\
\midrule
\texttt{ORDER\_ID} & DE4F289094 & C137CDBF36 & 531AD25CB6 \\
\texttt{CUSTOMER\_ID} & 68D475C962 & B33660B133 & 7534762BF4 \\
\texttt{REQUEST\_DATE} & 2024-07-16 & 2027-11-10 & 2029-10-23 \\
\texttt{ITEM\_ID} & 08DCE77F12 & 3B87A90B5B & FE71DAB5C6 \\
\texttt{PROJECT\_ID} & C67639F4D7 & 96F011CA11 & 6073C9F708 \\
\texttt{LINE\_ID} & B0E0EC6493 & 0146211D05 & 5373BE2532 \\
\texttt{MACHINE\_ID} & ACBBCA7164 & 12B048FC4C & 51D1298DF2 \\
\texttt{PRODUCT\_MODEL\_ID} & 70B95FEF3E & CB8DBA460A & EE8AE7158E \\
\texttt{LOCATION} & South-East Asia & East Asia & Eastern Europe \\
\texttt{PRICE\_EXACT} & 7.00 & 393.00 & 85.00 \\
\texttt{ITEM\_DESCRIPTION} & [187, 92, 157,\ldots] & [184, 242, 106, \ldots] & [51, 242, 199, \ldots] \\
\texttt{PROJECT\_DESCRIPTION} & [133, 42, 8,\ldots] & [38, 21, 165,\ldots] & [241, 241, 52,\ldots] \\
\texttt{MACHINE\_DESCRIPTION} & [147, 18, 3,\ldots] & [126, 252, 185,\ldots] & [57, 57, 92,\ldots] \\
\texttt{PRODMODEL\_DESCRIPTION} & [42, 149, 74, \ldots] & [112, 56, 28, \ldots] & [108, 54, 155, \ldots] \\
\bottomrule
\end{tabular}
\end{table}

\section{Complete Feature Space}
\label{app:features}

Table~\ref{tab:full_features} lists the complete feature space generated in Stage~1 of \faser{} (Section~\ref{sec:twostage}), before feature selection. The seven features retained in the final configuration (Table~\ref{tab:features}) are marked with a checkmark.

\begin{table}[H]
\centering
\caption{Complete engineered feature space (Stage 1 of \faser{}).}
\label{tab:full_features}
\footnotesize
\begin{tabular}{@{}p{3.3cm}p{3.0cm}c@{}}
\toprule
\textbf{Feature} & \textbf{Category} & \textbf{In final \faser{}} \\
\midrule
\seqsplit{sasrec\_score} & Sequential & -- \\
\seqsplit{sasrec\_rank} & Sequential & -- \\
\midrule
\seqsplit{user\_avg\_price} & Price & -- \\
\seqsplit{item\_price\_proxy} & Price & -- \\
\seqsplit{price\_diff} & Price & -- \\
\seqsplit{price\_ratio} & Price & -- \\
\midrule
\seqsplit{is\_compatible\_with\_current\_machine} & B2B Compatibility & \checkmark \\
\seqsplit{item\_machine\_support} & B2B Compatibility & \checkmark \\
\seqsplit{is\_compatible\_with\_current\_prodmodel} & B2B Compatibility & -- \\
\seqsplit{item\_prodmodel\_support} & B2B Compatibility & \checkmark \\
\seqsplit{is\_same\_product\_model\_as\_last} & B2B Compatibility & \checkmark \\
\midrule
\seqsplit{days\_since\_last\_purchase} & Recency \& Frequency & -- \\
\seqsplit{days\_since\_last\_purchase\_same\_item} & Recency \& Frequency & \checkmark \\
\seqsplit{user\_item\_freq\_hist} & Recency \& Frequency & \checkmark \\
\midrule
\seqsplit{item\_popularity} & Global & \checkmark \\
\seqsplit{item\_n\_machines\_train} & Global & -- \\
\seqsplit{is\_new\_machine} & Global & -- \\
\seqsplit{user\_location} & Global & -- \\
\seqsplit{event\_machine\_id} & Global & -- \\
\midrule
\seqsplit{item\_desc\_emb\_0} \ldots \seqsplit{item\_desc\_emb\_n} & Item Description Embedding & -- \\
\bottomrule
\end{tabular}
\end{table}
\FloatBarrier

All statistics used to compute these features are derived exclusively from the train split, as described in Section~\ref{sec:twostage}.

\section{Feature Selection: Statistical Details}
\label{app:feature_selection}

Table~\ref{tab:feature_selection_stats} reports the full results of the within-group AUC analysis used for feature selection (Section~\ref{sec:twostage}). Features with within-group variation below 5\% (\textit{\seqsplit{user\_avg\_price}}, \textit{\seqsplit{days\_since\_last\_purchase}}) were excluded prior to testing, as they are constant across all 200 candidates within a group and their intra-group AUC is undefined. For each remaining feature, we report the mean per-group AUC, the Ranking Power Score (RPS $= 2 \times |\text{mean AUC} - 0.5|$), the direction of the effect, the win rate, and the Benjamini--Hochberg FDR-adjusted p-value.

\begin{table}[H]
\centering
\caption{Within-group AUC feature selection results (train split, LOO protocol).}
\label{tab:feature_selection_stats}
\footnotesize
\begin{tabular}{@{}p{2.6cm}cccc@{}}
\toprule
\textbf{Feature} & \textbf{Mean AUC} & \textbf{RPS} & \textbf{Win Rate (\%)} & \textbf{$p$-adj (BH-FDR)} \\
\midrule
\seqsplit{item\_machine\_support} & 0.9078 & 0.8156 & 99.84 & $\approx 0$ \\
\seqsplit{is\_compatible\_with\_current\_machine} & 0.8808 & 0.7616 & 100.00 & $\approx 0$ \\
\seqsplit{item\_prodmodel\_support} & 0.8055 & 0.6110 & 90.81 & $\approx 0$ \\
\seqsplit{is\_compatible\_with\_current\_prodmodel} & 0.7110 & 0.4221 & 99.86 & $\approx 0$ \\
\seqsplit{user\_item\_freq\_hist} & 0.6644 & 0.3288 & 60.89 & $\approx 0$ \\
\seqsplit{is\_same\_product\_model\_as\_last} & 0.6634 & 0.3269 & 91.95 & $\approx 0$ \\
\seqsplit{days\_since\_last\_purchase\_same\_item} & 0.6329 & 0.2658 & 60.12 & $\approx 0$ \\
\seqsplit{item\_popularity} & 0.6120 & 0.2240 & 65.55 & $\approx 0$ \\
\seqsplit{item\_n\_machines\_train} & 0.5979 & 0.1958 & 63.37 & $\approx 0$ \\
\seqsplit{item\_price\_proxy} & 0.4580 & 0.0839 & 42.60 & $8.8\times10^{-129}$ \\
\seqsplit{price\_ratio} & 0.4580 & 0.0839 & 42.60 & $8.8\times10^{-129}$ \\
\seqsplit{price\_diff} & 0.5044 & 0.0089 & 51.24 & $3.6\times10^{-3}$ \\
\bottomrule
\end{tabular}
\end{table}
\FloatBarrier

All eligible features are statistically significant after FDR correction, but B2B Compatibility features clearly dominate (AUC $>0.70$). We note that \textit{item\_price\_proxy} and \textit{price\_ratio} yield identical AUC and $p$-values, since \textit{user\_avg\_price} is constant within each group, making the two features perfectly collinear within every group (Spearman $\rho=1.0$). \textit{price\_diff} is statistically significant only due to the large sample size (RPS $=0.009$), and its effect is practically negligible.

\section{Hyperparameter Search Spaces}
\label{app:hpo}
\begin{table*}[t]
\centering
\caption{Hyperparameter search spaces for all sequential baselines. All models use random search.}
\label{tab:hpo_spaces}
\footnotesize
\begin{tabular}{@{}p{1.7cm}p{11cm}c@{}}
\toprule
\textbf{Model} & \textbf{Search Space} & \textbf{\#Trials} \\
\midrule
FPMC & embedding\_size $\in\{32,64,128\}$; learning\_rate $\in[10^{-4},10^{-2}]$ (5 pts, log); reg\_weight $\in[10^{-5},10^{-2}]$ (4 pts, log); train\_batch\_size $\in\{1024,2048,4096\}$; loss\_type fixed to BPR & 30 \\
\midrule
GRU4Rec & embedding\_size $\in\{64,128,256\}$; hidden\_size $\in\{128,256,512\}$; num\_layers $\in\{1,2\}$; dropout\_prob $\in\{0.1,0.2,0.3,0.4\}$; learning\_rate $\in[10^{-4},10^{-2}]$ (5 pts, log); weight\_decay $\in[10^{-6},10^{-4}]$ (3 pts, log); loss\_type $\in\{$BPR, CE$\}$; train\_batch\_size $\in\{1024,2048\}$; sampling\_size $\in\{1,3,5\}$ & 50 \\
\midrule
NARM & embedding\_size $\in\{64,128\}$; hidden\_size $\in\{128,256\}$; n\_layers $\in\{1,2\}$; dropout\_prob $\in\{0.3,0.5\}$; learning\_rate $\in[10^{-4},10^{-3}]$ (3 pts, log); loss\_type fixed to CE & 30 \\
\midrule
NextItNet & embedding\_size $\in\{64,128\}$; n\_layers $\in\{2,4\}$; kernel\_size fixed to 3; dilations $\in\{[1,2],[1,2,4,1]\}$ (matched to n\_layers); learning\_rate $\in[10^{-4},10^{-3}]$ (3 pts, log); dropout\_prob $\in\{0.3,0.5\}$; loss\_type fixed to CE & 50 \\
\midrule
BERT4Rec & embedding\_size $\in\{64,128,256\}$; n\_layers $\in\{1,2,3\}$; n\_heads $\in\{2,4,8\}$ (must divide hidden\_size); hidden\_size $\in\{64,128,256\}$; inner\_size $\in\{128,256,512\}$; hidden\_dropout\_prob, attn\_dropout\_prob $\in\{0.3,0.4,0.5,0.6\}$; learning\_rate $\in[10^{-4},10^{-3}]$ (4 pts, log); weight\_decay $\in[10^{-5},10^{-4}]$ (3 pts, log); mask\_ratio $\in\{0.1,0.2,0.3,0.4\}$; hidden\_act $\in\{$gelu, relu$\}$; train\_batch\_size $\in\{64,128,256\}$; loss\_type fixed to CE & 50 \\
\midrule
FDSA & embedding\_size $\in\{64,128\}$; feature\_embedding\_size $\in\{16,32\}$; n\_layers $\in\{2,4\}$; n\_heads $\in\{2,4\}$ (must divide embedding\_size); learning\_rate $\in[10^{-4},10^{-3}]$ (3 pts, log); attn\_dropout\_prob $\in\{0.3,0.5\}$; loss\_type $\in\{$BPR, CE$\}$ & 20 \\
\midrule
SASRec & embedding\_size $\in\{128,256,512\}$ (must be divisible by n\_heads); n\_layers $\in\{2,4\}$; n\_heads $\in\{2,4,8\}$; learning\_rate $\in[10^{-5},10^{-3}]$ (5 pts, log); hidden\_dropout\_prob $\in\{0.3,0.4,0.5\}$; dropout\_rate $\in\{0.1,0.2,0.3\}$; weight\_decay $\in[10^{-5},10^{-4}]$ (3 pts, log); max\_seq\_length $\in\{100,200,300\}$; loss\_type $\in\{$CE, BPR$\}$; sampling\_size $\in\{1,3,5\}$ & 50 \\
\midrule
RepeatNet & embedding\_size $\in\{64,128,256\}$; hidden\_size $\in\{64,128,256\}$; joint\_train $\in\{$False, True$\}$; dropout\_prob $\in\{0.3,0.4,0.5\}$; learning\_rate $\in[10^{-5},10^{-3}]$ (5 pts, log); weight\_decay $\in[10^{-5},10^{-4}]$ (3 pts, log); loss\_type $\in\{$CE, BPR$\}$; sampling\_size $\in\{1,3,5\}$ & 50 \\
\bottomrule
\end{tabular}
\end{table*}

For each sequential baseline, hyperparameters were tuned via random search under both the LOO and Temporal Split protocols independently, using RecBole~\cite{zhao2021recbole} and optimizing NDCG@20 on the validation set. Table~\ref{tab:hpo_spaces} reports the search space and number of trials for each model. The \emph{Pop} baseline requires no tuning, as it is a non-parametric model based solely on item occurrence counts in the training set; we instead evaluate it across a range of time windows (14, 30, 60, 90, 180, and 365 days), as reported in Table~\ref{tab:popularity_windows}.

Across all models, early stopping used a patience of 10 epochs (200 max epochs) based on validation NDCG@20, and invalid combinations (e.g., embedding sizes not divisible by the number of attention heads) were automatically resampled. The best configuration for each model and protocol is available in the online repository.

\section{Statistical Significance Tests: Full Statistics}
\label{app:significance}

Table~\ref{tab:significance_full} reports the complete paired significance test statistics for \faser{} vs.\ SASRec (Section~\ref{sec:results}), including the exact test statistics underlying the $p$-values reported in the main text.

\begin{table}[H]
\centering
\caption{Full paired significance test statistics, \faser{} vs.\ SASRec.}
\label{tab:significance_full}
\footnotesize
\begin{tabular}{@{}p{1.6cm}p{1.2cm}p{1.6cm}rl@{}}
\toprule
\textbf{Protocol} & \textbf{Metric} & \textbf{Test} & \textbf{Statistic} & \textbf{$p$-value} \\
\midrule
\multirow{4}{*}{LOO} & Recall@20 & Paired $t$-test & $t=2.59$ & $p < 0.01$ \\
& Recall@20 & Wilcoxon & $W=195.5$ & $p < 0.01$ \\
& NDCG@20 & Paired $t$-test & $t=1.31$ & $p = 0.0955$ \\
& NDCG@20 & Wilcoxon & $W=1{,}313.5$ & $p = 0.0576$ \\
\midrule
\multirow{4}{*}{Temporal} & Recall@20 & Paired $t$-test & $t=23.86$ & $p < 0.0001$ \\
& Recall@20 & Wilcoxon & $W=2{,}921{,}815$ & $p < 0.0001$ \\
& NDCG@20 & Paired $t$-test & $t=28.34$ & $p < 0.0001$ \\
& NDCG@20 & Wilcoxon & $W=53{,}826{,}490$ & $p < 0.0001$ \\
\bottomrule
\end{tabular}
\end{table}
\FloatBarrier

Under the Temporal Split, both tests were computed over $n=42{,}766$ paired test events, guaranteeing high statistical power. Under LOO, the sample is much smaller ($n=219$ paired test events, one per user), which limits statistical power; however, the Recall@20 is still significant, with $p<0.01$.

\end{document}